\documentclass[twocolumn]{webofc}

\usepackage[varg]{txfonts}   
\usepackage{hyperref}
\usepackage{url}
\hypersetup{colorlinks=true,citecolor=blue,urlcolor=blue,linkcolor=blue}
\usepackage{epsfig,graphicx,float,color}
\usepackage{amssymb}
\usepackage{amsmath}
\usepackage{physics} 
\usepackage[normalem]{ulem}
\begin{document}
\title{On the nature of shape coexistence and quantum phase transition phenomena in odd-even systems}
%
%

\author{
\firstname{Esperanza} \lastname{Maya-Barbecho} \fnsep\thanks{\email{esperanza.maya@alu.uhu.es }} \and
\firstname{Jos\'e-Enrique} \lastname{Garc\'ia-Ramos} \inst{1,2}\fnsep\thanks{\email{enrique.ramos@dfaie.uhu.es}}}

\institute{Departamento de Ciencias Integradas y Centro de Estudios Avanzados en F\'isica, Matem\'atica y Computaci\'on, Universidad de Huelva, 21071 Huelva, Spain 
\and Instituto Carlos I de F\'{\i}sica Te\'orica y Computacional, Universidad de Granada, Fuentenueva s/n, 18071 Granada, Spain}

\abstract{In this contribution, we examine the relationship between shape coexistence and quantum phase transitions in odd-even nuclei. We focus on the region near $Z=40$, where intruder configurations play a major role and where a quantum phase transition is observed around $N=60$. We employ the intrinsic-state formalism of the Interacting Boson–Fermion Model with configuration mixing and investigate the influence of selected interaction terms.}

\maketitle
\section{Introduction}
Quantum Phase Transitions (QPTs) and shape coexistence are key concepts for understanding nuclear phenomena. The concept of QPT is applied in regions where a rapid emergence of deformation is observed as the neutron (or proton) number changes \cite{Cejn09,Cejn10}. In even-even nuclei, clear indications of QPTs include the two-neutron separation energies, S$_{2n}$, nuclear charge radii, the excitation energy of the $2_1^+$ state, the energy ratio $E(4_1^+)/E(2_1^+)$, and the transition-strength ratio $B(E2: 4_1^+\rightarrow 2_1^+)/B(E2: 2_1^+ \rightarrow 0_1^+)$. For odd-even nuclei, comparable systematic trends are found, which may be enhanced or hindered, depending on which orbitals are occupied by the odd fermion \cite{Petr2011}.

The concept of shape coexistence was first put forward in the seminal work \cite{morinaga56} to account for the nuclear structure of some excited states in $^{16}$O. Since then, it has become crucial for interpreting experimental trends in regions near proton or neutron shell closures, i.e., $Z, N = 2, 8, 20, 28, 40, 50, 82$ \cite{hey83, wood92, heyde11, Garr22}. A further illustrative case in medium-mass nuclei is $^{40}$Ca (a doubly magic nucleus), whose spherical ground state coexists with both a deformed and a superdeformed band. These bands are associated with distinct particle-hole (p-h) configurations, specifically 0p-0h, 2p-2h, and 4p-4h excitations, respectively \cite{Caur07}. In odd-even heavy nuclei, examples of the coexistence of different configurations were also recognized early on. Notably, in Hg isotopes a pronounced isotope shift between $A=185$ and $187$ was observed \cite{Bonn1972}, indicating an abrupt change in deformation between neighboring isotopes.

In this contribution we will examine the connection between QPTs and shape coexistence, two phenomena that may seem unrelated but that, as we will show, display important similarities. We will focus on the region around $Z=40$ and on odd-even nuclei. Both QPTs and shape coexistence are characterized by abrupt structural changes along isotopic or isotonic chains and by the appearance of very low-lying $0^+$ states. As a consequence, the excitation energy of the $2_1^+$ state may decrease, or the $B(E2:2_1^+\rightarrow 0_1^+)$ value may rise sharply within only a few mass units. Moreover, in both situations the nuclear radius can deviate from an otherwise linear trend, and the intensities of two-nucleon transfer reactions can increase rapidly. Nevertheless, there are also notable differences. In particular, shape coexistence typically involves a family of intruder states whose excitation energies follow a parabolic systematics centered around mid-shell, and these states usually exhibit a deformation different from that of the ground-state band. Such a pattern is not found in the case of a QPT. To carry out this study we will use the intrinsic-state formalism of the Interacting Boson-Fermion Model with configuration mixing (IBFM-CM), which was recently presented in \cite{Maya2025, Levi2025, Maya2025b}.

The region around $Z=40$, in particular, regarding the Zr isotopes, but also the Sr ones, is an ideal region to study the interplay between shape coexistence and the presence of a QPT, that is the reason for focusing on this mass region in this work. On the one hand, this region shows all the hints pointing to the presence of a QPT but, at the same time, one can see in the energy systematics that a set of deformed  states becomes approximately degenerate around $N=60$, therefore, one can say that shape coexistence is present in the spectrum.  

This contribution is organized as follows: in Section \ref{sec:exp} we present some key experimental observables of the region of interest; in Section \ref{sec:formalism} the used formalism is presented; in Section \ref{sec:results} we present a schematic calculation to show the effect of the odd nucleon; finally, in Section \ref{sec:conclu} the conclusions are presented.

\section{The region of interest: Z$\approx 40$ and N$\approx 60$}
\label{sec:exp}
The area near $N=60$ and $Z=40$ is well known for a rapid onset of nuclear deformation. As discussed in \cite{Fede77}, this behavior was successfully interpreted as arising from the simultaneous filling of spin-orbit partner orbitals by neutrons and protons, specifically, the proton 1g$_{9/2}$ and neutron 1g$_{7/2}$ shells, which promotes energetically favorable proton 2p-2h excitations due to the spin-orbit partner interaction. More recently, the same effect has also been accounted for in \cite{Togashi16} in terms of the nuclear tensor interaction.

\begin{figure}[hbt]
    \centering
    \includegraphics[width=0.9\linewidth]{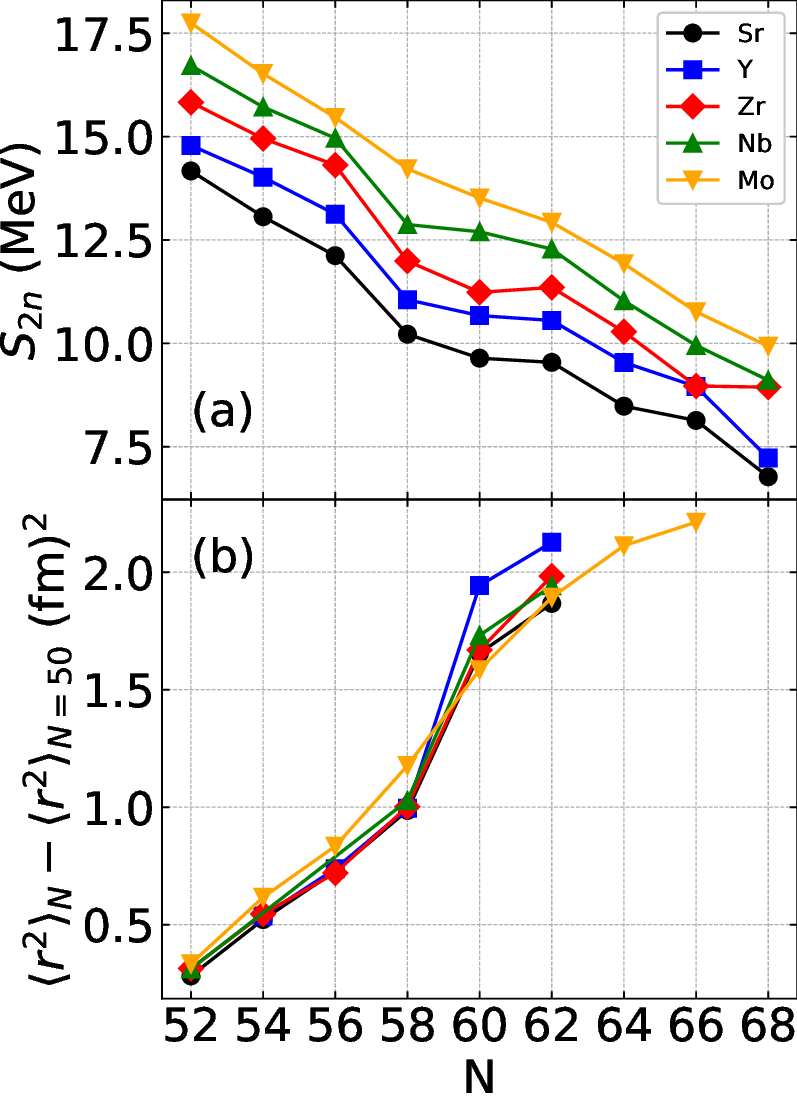}
    \caption{a) Experimental S$_{2n}$ and  b) experimental mean-square radii for Sr, Y, Zr, Nb, and Mo isotopes as a function of the even neutron number.} 
\label{fig:s2n_r2}
\end{figure}

Information about the nuclear deformation can be obtained, on the one hand, in a quite direct way studying the systematics of the nuclear charge radii. On the other hand, the study of the S$_{2n}$ also provides an indirect way to analyze the evolution of the nuclear deformation over an isotope chain. Because of the strong pairing component of the nuclear deformation, it is expected that odd and even nuclei will behave distinctly, hence, we have decided to present results for S$_{2n}$ and charge radii for even neutron number and odd or even proton number. In Fig.~\ref{fig:s2n_r2}, the S$_{2n}$ and the charge radii are depicted for the nuclei Sr ($Z=38$), Y ($Z=39$), Zr ($Z=40$), Nb ($Z=41$) and Mo ($Z=42$) around $N=60$.   

One can observe how the onset of deformation is quite similar for Sr, Y, Zr, and Nb, while Mo is placed precisely at the edge where a smooth behavior is shown. Indeed, this is clearly seen in both S$_{2n}$ and charge radii. No clear differences are observed between even-even and odd-even nuclei, although the increase of radii at $N=60$ is slightly larger in odd-even nuclei.

It is worth noting that this behavior observed in S$_{2n}$ is also associated with the existence of a QPT \cite{diep80a}. The nature of the QPT can be connected with the coexistence of two minima in a single energy surface (Type I QPT) \cite{diep80a} or to the crossing of two different configurations (Type II QPT) \cite{Gavr19}, i.e., with the presence of shape coexistence.

\section{The formalism}
\label{sec:formalism}
\subsection{The Hamiltonian}
The Interacting Boson-Fermion Model (IBFM) \cite{Iach1991} extends the  Interacting Boson Model (IBM) \cite{iach87} by coupling a single unpaired nucleon (fermion) to an even-even boson core composed of $s$ ($L=0$) and $d$ ($L=2$) bosons. The number of bosons $N$ corresponds to half the number of valence nucleons, excluding the odd fermion.

The general IBFM Hamiltonian can be decomposed as
\begin{equation}
\hat H = \hat H_B + \hat H_F + \hat H_{BF},
\end{equation}
where $\hat H_B$ describes the boson core, $\hat H_F$ the single-particle fermion, and $\hat H_{BF}$ the boson-fermion interaction.

To incorporate intruder excitations (2p–2h), the space is extended to a configuration-mixed basis $[N] \oplus [N+2]$, and, hence, the Hamiltonian is enlarged in the following way
\begin{equation}
\hat H = \hat P_N^\dagger \hat H^N \hat P_N + \hat P_{N+2}^\dagger (\hat H^{N+2} + \Delta^{N+2}) \hat P_{N+2} + \hat V_{\text{mix}}^{N,N+2},
\end{equation}
where $\hat P_N$ and $\hat P_{N+2}$ are the projectors onto regular and intruder spaces, respectively. The term $\Delta^{N+2}$ accounts for the energy offset of the intruder configuration, and $\hat V_{\text{mix}}^{N,N+2}$ is the part of the Hamiltonian that connects the two configurations $[N]$ and $[N+2]$.

The mixing term is given by
\begin{equation}
\label{Vmix_boson}
\hat V_{\text{mix}}^{N,N+2} = \omega_0^{N,N+2}[s^\dagger s^\dagger + ss]^{(0)} + \omega_2^{N,N+2}[d^\dagger d^\dagger + \tilde{d} \tilde{d}]^{(0)},
\end{equation}
where it is assumed that the fermion contribution does not depend on the orbit and, hence, it can be absorbed into the boson one. Moreover, it is commonly assumed $\omega_0^{N,N+2} = \omega_2^{N,N+2} \equiv \omega$ (see \cite{Gavr22b,Gavr2023}). Note that this is not the most general term and $(a^\dagger_j \tilde{a}_{j'})^{(2)} \cdot (\tilde{d} \tilde{d})^{(2)}+ h.c.$ or $(a^\dagger_j \tilde{a}_{j'})^{(2)} \cdot (s \tilde{d})^{(2)}+ h.c.$ terms, among others, could be added to the mixing term.

The fermion Hamiltonian is diagonal,
\begin{equation}
\hat H_F^i = \sum_j \epsilon_j^i \hat n_j,
\end{equation}
where $\hat n_j$ is the fermion number operator in orbit $j$, and $\epsilon_j^i$ are the single-particle energies, with $i$ standing for $N$ or $N+2$.

For the boson part of the Hamiltonian, in each configuration an extended consistent-Q formalism \cite{warner83} will be used,
\begin{equation}
\hat H_B^i = \varepsilon_i \hat n_d + \kappa_i' \hat L \cdot \hat L + \kappa_i \hat Q(\chi_i) \cdot \hat Q(\chi_i).
\end{equation}
This form provides sufficient flexibility to describe a wide range of nuclei.

The boson-fermion interaction is structured into three components
\begin{equation}
\hat H_{BF}^i = \hat {H}_{\mathrm{BF}}^{\mathrm{MON},i} + \hat{H}_{\mathrm{BF}}^{\mathrm{QUAD},i} + \hat{H}_{\mathrm{BF}}^{\mathrm{EXC},i},
\end{equation}
corresponding to the monopole, quadrupole, and exchange terms,

\begin{equation}
  \begin{aligned}
    & \hat{H}_{\mathrm{BF}}^{\mathrm{MON},i}=\sum_j A_j^i\left[d^{\dagger} \times \tilde{d}\right]^{(0)} \left[a_j^{\dagger} \times \tilde{a}_j\right]^{(0)}, \\
    & \hat{H}_{\mathrm{BF}}^{\mathrm{QUAD},i}=\sum_{j j^{\prime}} \Gamma_{j j^{\prime}}^i\left[\hat{Q}(\chi_i) \times \left[a_j^{\dagger} \times \tilde{a}_{j^{\prime}}\right]^{(2)}\right]^{(0)}, \\
    & \hat{H}_{\mathrm{BF}}^{\mathrm{EXC},i}= \sum_{j j^{\prime} j^{\prime \prime}} \Lambda_{j j^{\prime}}^{j^{\prime \prime},i}:\left[\left[d^{\dagger} \times \tilde{a}_j\right]^{\left(j^{\prime \prime}\right)} \times\left[\tilde{d} \times a_{j^{\prime}}^{\dagger}\right]^{\left(j^{\prime \prime}\right)}\right]^{(0)}:,
\end{aligned}
\end{equation}
where $:$ denotes normal ordering and $\tilde{a}_{j,m}= (-1)^{j-m} a_{j,-m}$.

Moreover, we closely follow the microscopic interpretation of the IBFM proposed in \cite{Schol1985}. Hence,
\begin{equation}
\begin{aligned}
A_j & =-\sqrt{5(2 j+1)} A_0, \\
\Gamma_{j j^{\prime}} & =\sqrt{5} \gamma_{j j^{\prime}} \Gamma_0, \\
\Lambda_{j j^{\prime}}^{ j^{\prime \prime}} & =-2 \sqrt{\frac{5}{2 j^{\prime \prime}+1}} \beta_{j j^{\prime \prime}} \beta_{j^{\prime} j^{\prime \prime}} \Lambda_0,
\end{aligned}
\end{equation}
where
\begin{equation}
    \begin{aligned}
\gamma_{j j^{\prime}} & =\left(u_j u_{j^{\prime}}-v_j v_{j^{\prime}}\right) Q_{j j^{\prime}}, \\
\beta_{j j^{\prime}} & =\left(u_j v_{j^{\prime}}+v_j u_{j^{\prime}}\right) Q_{j j^{\prime}}, \\
Q_{j j^{\prime}} & =\left\langle j|| Y^{(2)} \| j^{\prime}\right\rangle,
\end{aligned}
\end{equation}
where $Y^{(2)}$ is the rank-2 spherical harmonic. 

For our schematic calculation, we impose $v_j=v$ ($v^2+u^2=1$), with $N_p = \sum_j (2j+1) v_j^2$ and $N_p=7$. In particular, we will consider $j=1/2, 3/2$ and 5/2 and, therefore, $v=\sqrt{\frac{7}{12}}$ and $u=\sqrt{\frac{5}{12}}$. This choice leaves only three free parameters for the boson-fermion interaction. 

\subsection{Intrinsic-state formalism}
To explore the geometry of the IBFM-CM (Hamiltonian, we employ the intrinsic-state formalism. The first step is to construct a boson condensate that incorporates the deformation parameters $(\beta,\gamma)$\cite{gino80,diep80a,diep80b},
\begin{equation}
\begin{aligned}
 |N;\beta,\gamma\rangle &= \frac{1}{\sqrt{N!}} 
  \left(\frac{1}{\sqrt{1 + \beta^2}}\right)^N \\
  &\times
 \left(s^\dagger + \beta \cos\gamma\, d_0^\dagger + \frac{1}{\sqrt{2}} \beta \sin\gamma (d_{+2}^\dagger + d_{-2}^\dagger)\right)^N |0\rangle.
\end{aligned}
\end{equation}

To consider the effect of the fermion, we assume a basis $|N;\beta,\gamma\rangle \otimes |j m\rangle$ \cite{Levi1988}. Hence, the IBFM Hamiltonian can be written in matrix form (see Refs.~\cite{Levi1988, Alon1992, Maya2025b})
\begin{equation}
\mathcal{H}_{\text{IBFM}}(N,\beta,\gamma) = \sum_{j_1 m_1 j_2 m_2} \mathcal{M}_{j_1 m_1, j_2 m_2}(N,\beta,\gamma)\, a_{j_1 m_1}^\dagger a_{j_2 m_2}.
\end{equation}
In the axial symmetry case, 
this matrix is block-diagonal in $m$, simplifying the diagonalization. 

To consider the 2p-2h configuration we have to enlarge the Hilbert space  \cite{Frank04}, 
\begin{equation}
\label{HH_CM}
\begin{aligned} 
\mathcal{H}_{\text{IBFM}}^{\text{CM}}(N,\beta,\gamma) &= \sum_{i i';j_1 m_1 j_2 m_2} \mathcal{M}^{CM}_{i i', j_1 m_1, j_2 m_2}(N,\beta,\gamma)\\
&\times \hat P_i^\dagger \, a_{j_1 m_1}^\dagger a_{j_2 m_2}\, \hat P_{i'},
\end{aligned} \end{equation}
where $i,i'$ correspond to either $N$ or $N+2$, refering to the regular and intruder subspaces, respectively and,
\begin{equation}
\label{H_CM}
{\cal M}^{CM}(N,\beta,\gamma)=\left (
\begin{array}{@{\hspace{0.2em}}c@{\hspace{0.3em}}c@{\hspace{0.2em}}}
{\cal M}(N,\beta,\gamma)& \Omega_{BF}(\beta)\\
\Omega_{BF}(\beta)& {\cal M}(N+2,\beta,\gamma)
\end{array}
\right ),
\end{equation}
with ${\cal M}(N,\beta,\gamma)$ and ${\cal M}(N+2,\beta,\gamma)$ corresponding to the matrices of the regular and the intruder Hamiltonian and $\Omega_{BF}(\beta)$ being the matrix form of the mixing operator $V_\text{mix}(N, \beta)$. 
Indeed, $\Omega_{BF}(\beta)$ 
is diagonal and if Eq.~(\ref{Vmix_boson}) is assumed,
it is proportional to the identity\cite{Maya2025b}. 
The total dimension of (\ref{H_CM}) is at maximum $2\sum_j (2j+1)$ \cite{Maya2025} although the total number of distinct eigenfunctions and eigenvalues is $\sum_j (2j+1)$ because the Hamiltonian only connects states with $\Delta m= 0,\pm 2$. 

For each eigenvalue, one must determine the equilibrium values of $\beta$ and $\gamma$, denoted as $\beta_0$ and $\gamma_0$, that minimize the associated energy surface \cite{Petr2011}. In general, these equilibrium values differ from one eigenvalue to another and also from the boson ones. 
This point is particularly important because the wave functions evaluated at their respective equilibrium values are, in general, no longer orthogonal. In the axially symmetric case, the projection of the angular momentum on the symmetry axis, $K$, is conserved and, therefore, states with different $K$ remain orthogonal, although states with the same $K$ and different equilibrium deformations do not necessarily do so \cite{Maya2025b,Maya2026}.
\begin{figure}[hbt]
    \centering
    \includegraphics[width=0.8\linewidth]{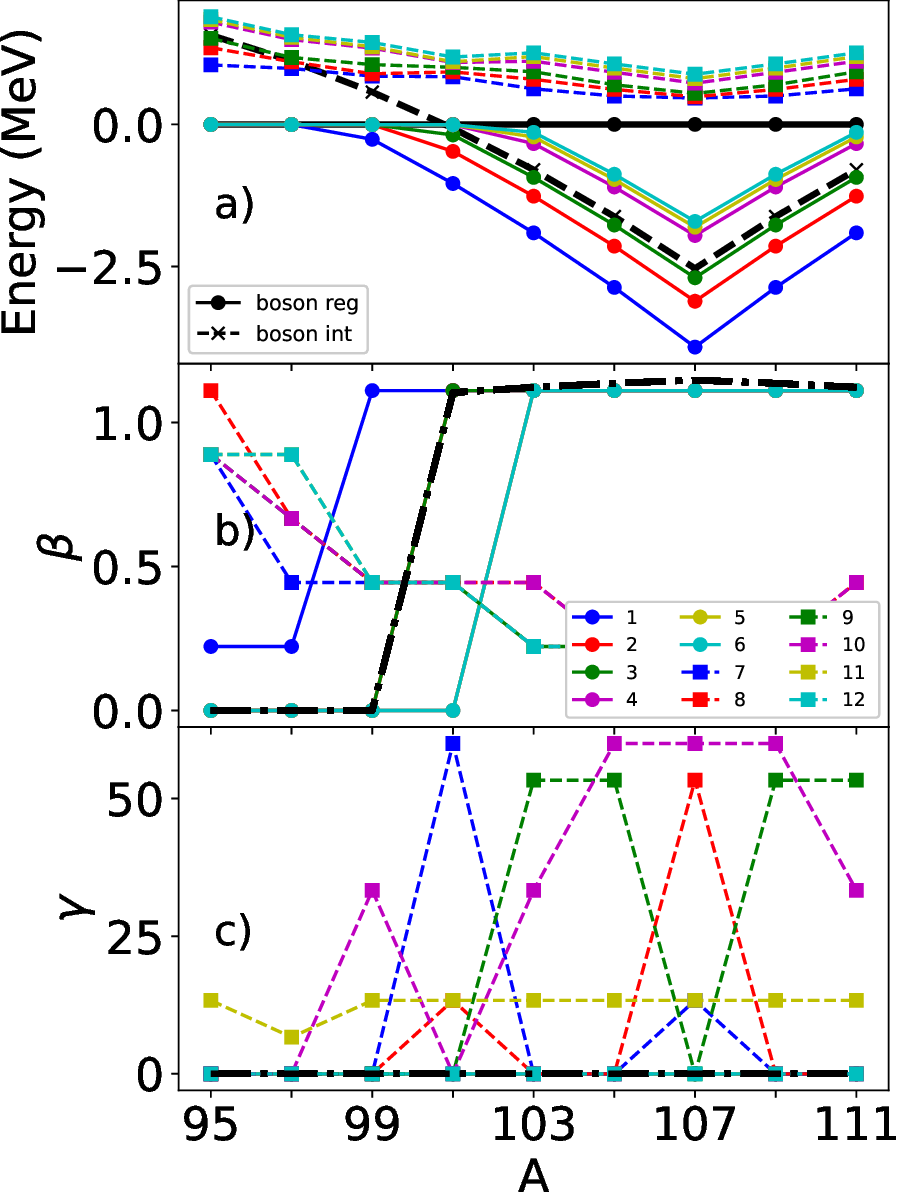}
    \caption{Equilibrium value of energies and $\beta$ and $\gamma$ deformation parameters for the schematic isotope chain. a) Unperturbed boson energies (thick black lines) and fermion energies of the different orbits. b) Equilibrium value of $\beta$ for the fermion orbits (thick black line for boson ground state). c) Equilibrium value of $\gamma$ for the fermion orbits (thick black line for boson ground state). Full lines with full circles for the six lower levels, dashed lines with full squares for the six upper ones.} 
\label{fig:equilibrium} 
\end{figure}

\section{Results}
\label{sec:results}
We will study the effect of the boson-fermion interaction considering a schematic representation of shape coexistence in even-even nuclei in the $Z=40$ region and then adding the boson-fermion part. Hence, we will assume a regular configuration, $[N]$, with a Hamiltonian with parameters $\varepsilon^N=1$ MeV and zero for the rest, while for the intruder configuration, $[N+2]$, the Hamiltonian will have $\kappa^{N+2}=-0.030$ MeV, $\chi^{N+2}=-0.8$  and zero for the rest of parameters. Moreover, we will consider an energy offset for the intruder configuration $\Delta^{N+2}=2.5$ MeV, with a mixing strength $\omega=0.015$ MeV. Therefore, the regular configuration is purely vibrational, while the intruder one is deformed. Under this Hamiltonian the configurations will cross at $A=100$ (for bosons), as it happens experimentally in even-even Zr or Sr (see panel a) of Fig.~\ref{fig:equilibrium}). 
\begin{figure}[hbt]
    \centering
    \includegraphics[width=1\linewidth]{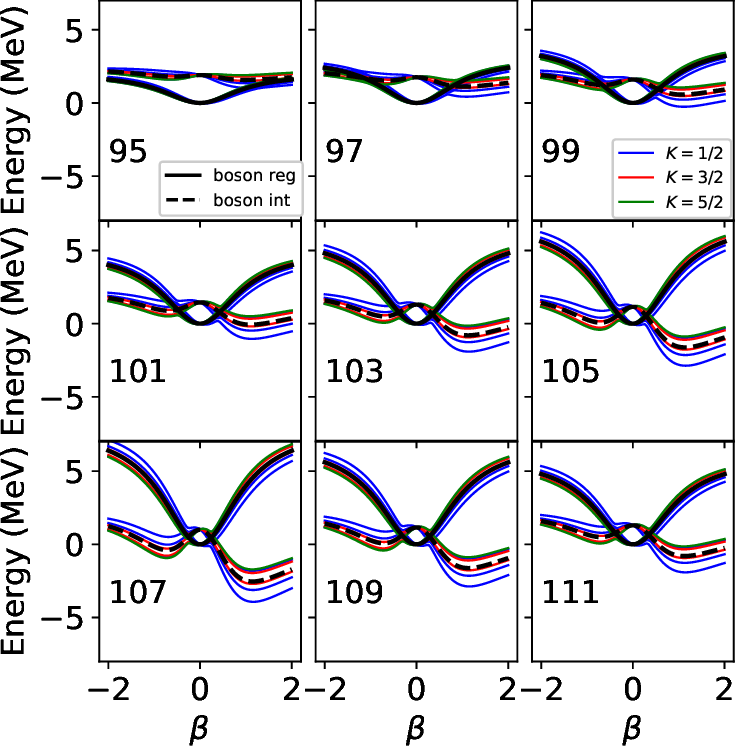}
    \caption{Axial energy curves for the fermion orbits over the isotope chain. The fermion lines are labeled with its $K$ value. The thick black lines correspond to the unperturbed boson energy curves, full for the regular and dashed lines for the intruder configuration.} 
\label{fig:2D-plots}
\end{figure}

We aim to study how the boson–fermion interaction modifies the energy surface by focusing on the fp shell, and thus on the angular momenta $j=1/2, 3/2$, and $5/2$. These values effectively correspond to the orbitals associated with negative-parity states in odd–even nuclei near $Z=40$. More specifically, our goal is to understand how the boson–fermion coupling influences the onset of deformation and the emergence of a QPT. Taking into account the analysis presented in \cite{Iach2011,Petr2011,Maya2025}, the impact of the various Hamiltonian terms is well understood. In particular, the monopole and exchange contributions ($A_0>0$ and $\Lambda_0>0$) both strengthen the $\frac{\beta^2}{1+\beta^2}$ term in the energy surface, thereby favoring the spherical regime ($\beta\approx 0$). However, whereas the monopole term acts in the same way for all orbits, the exchange term produces orbit-dependent effects. The quadrupole term is also orbit dependent: in one case it promotes the development of deformation, while in the other it suppresses it. 

In particular, for both the regular and intruder sectors we take
\begin{equation}
    \begin{aligned}
    \epsilon_j^N=\epsilon_j^{N+2}&=0\, \text{MeV},\\   
        A_0^N=A_0^{N+2}&= 0\, \text{MeV}, \\
        \Gamma_0^N=\Gamma_0^{N+2}&=-1.0 \, \text{MeV},\\
        \Lambda_0^{N}=\Lambda_0^{N+2}&=0  \, \text{MeV}, \\
        \chi^{N}=0, ~\chi^{N+2}&=-0.8. \\
    \end{aligned}
\end{equation}
This parameter set is designed to trigger the onset of deformation in the lighter isotopes. Specifically, Fig.~\ref{fig:equilibrium} shows the boson unperturbed energies in panel a), whereas panels b) and c) display the equilibrium values of $\beta$ and $\gamma$. These panels illustrate that the onset of deformation, together with the emergence of a QPT, takes place at $A=100$ ($101$ in panel) for the boson case. Fig.~\ref{fig:equilibrium} also shows the results for the $12$ fermion levels, indicating that in the ground state deformation sets in at $A=99$, in two additional states the transition occurs at $A=101$, and in three others at $A=103$. Concerning $\gamma$, it is equal to zero for the six lowest states, while for the six upper ones it fluctuates along the chain. In most of these cases the equilibrium value of $\beta$ is small and, therefore, $\gamma$ is not well defined.

A complementary perspective on the impact of the boson–fermion interaction is obtained by displaying the energy curves while maintaining axial symmetry, as shown in Fig.~\ref{fig:2D-plots}. This representation is particularly useful because it makes it possible to use the projection on the symmetry axis, $K$, as a quantum number. The figure presents the $12$ fermionic energy surfaces together with the unperturbed boson ones. It can be clearly seen that the boson–fermion interaction lowers the first $K=1/2$ curve, whereas the curves with $K=3/2$ and $K=5/2$ are shifted to higher energies. In addition, already at $A=99$ the deformed (intruder) configuration becomes the ground state of the system. The same conclusion is evident in Fig.~\ref{fig:equilibrium}, where the ground state is associated with a deformed minimum. Finally, Fig.~\ref{fig:2D-plots} also highlights the coexistence of two minima across the different curves.

\begin{figure}[hbt]
    \centering
    \includegraphics[width=1\linewidth]{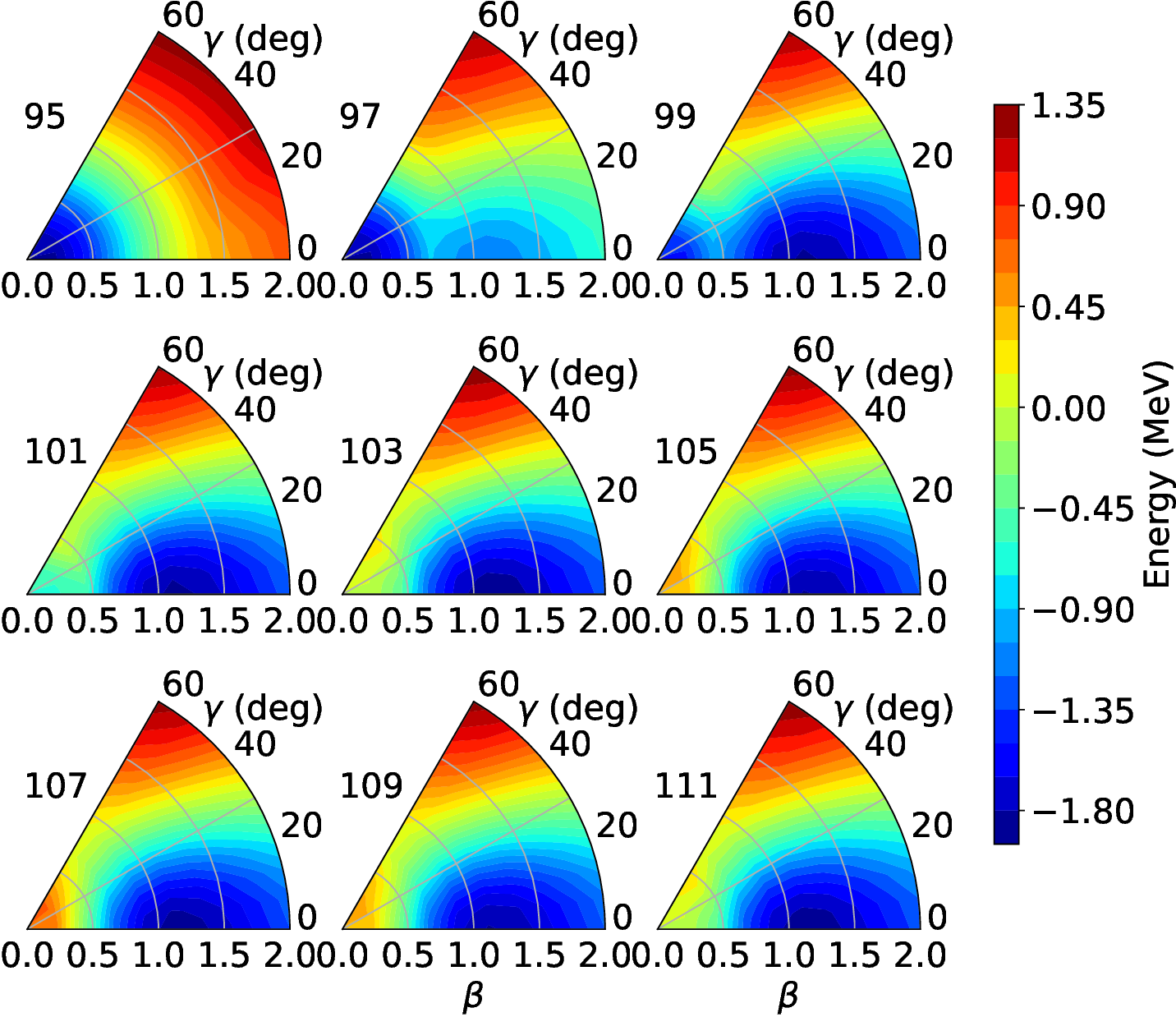}
    \caption{Triaxial energy surface for the first orbit along the isotope chain.} 
\label{fig:3D-plots}
\end{figure}

We may also display the triaxial energy surfaces. Fig.~\ref{fig:3D-plots} shows these surfaces for the first energy level across the full isotope chain. One can observe how the energy landscape changes from a spherical minimum into a well deformed one, and at $A=97$ and $99$ two distinct minima clearly coexist. Comparable behavior is found for higher-lying energy surfaces (not shown in this contribution). In particular, the next five energy surfaces also show coexistence, but the emergence of deformation is shifted to larger mass numbers, occurring at either $A=101$ or $103$. For the Hamiltonian employed, no triaxial minimum is obtained.

The presence of two coexisting minima is a clear hint for the existence of a first order QPT. Moreover, the presence of two configurations implies that the QPT is of Type II \cite{Gavr19}. For the used Hamiltonian, the boson-fermion interaction favors the onset of deformation and the appearance of a QPT in lighter isotopes.

\section{Conclusions}
\label{sec:conclu}
In this contribution, we employed the recently introduced IBFM-CM intrinsic-state formalism \cite{Maya2025, Levi2025, Maya2025b} together with a schematic Hamiltonian to emulate the behavior of odd-even nuclei around $Z=40$. We first summarized the experimental status in this mass region, focusing on two-neutron separation energies and charge radii. We then presented a condensed description of the IBFM-CM intrinsic-state formalism. Finally, we reported the results obtained with a schematic Hamiltonian.

The schematic Hamiltonian examined in this work represents a vibrational boson Hamiltonian for the regular sector and a well deformed one for the intruder sector, with the parameters kept fixed across the entire isotope chain. For the boson–fermion contribution, three single-particle orbits are considered, $j=1/2, 3/2$, and $5/2$, together with a constant quadrupole term. Using this parameter set, the QPT emerges in lighter nuclei than in the boson case, highlighting that the boson–fermion component can shift 
the onset of a QPT. It would be especially relevant to analyze the influence of the boson–fermion interaction in situations where the boson interaction alone does not lead to a crossing between the regular and intruder configurations. This is expected to be the case for Tc ($Z=43$) and Rh ($Z=45$), which lie beyond Mo ($Z=42$), i.e., beyond the border of the region where the sudden onset of deformation is observed (see Fig.~\ref{fig:s2n_r2}). 

\section{Acknowledgements}
We thank P. Van Isacker and P. Martín-Higueras for enlightening discussions. This work was partially supported by grant  PID2022-136228NB-C21 funded by MCIN/AEI/10.13039/50110001103 and ``ERDF A way of making Europe''. Resources supporting this work were provided by the CEAFMC and Universidad de Huelva High Performance Computer (HPC@UHU) funded by ERDF/MI\-NE\-CO project UNHU-15CE-2848.

\bibliography{references-IBM-CM,references-QPT,Refs_Pablo}
\end{document}